# Robust production of cubic boron arsenide (c-BAs)

Zhexue Chen[1,2], Hongwei Ni[2,3], Nansen Chen[2], Bin Gui[2], Dongxue Chen[1,2,3*]

1. School of Biomedical Engineering, University of Science and Technology of China, Suzhou 215123, China

2. Suzhou Institute for Advanced Research, University of Science and Technology of China, Suzhou 215123, China

3. School of Physics, University of Science and Technology of China, Hefei 230026, China

[*]Corresponding author, Email:dxch@ustc.edu.cn

**Abstract:** Wide-bandgap semiconductors have become key materials for high-power devices, high-end chips, thermal management, and advanced computing. Cubic boron arsenide (c-BAs), a novel wide-bandgap (approximately 1.835 eV) semiconductor, has attracted much attention in condensed matter physics and semiconductor materials research in recent years. More importantly, c-BAs exhibits diamond level thermal conductivity (exceeding 1300 W/m·K at room temperature) and ultrahigh bipolar carrier mobility (about 1600 $cm^2/V·s$). However, the synthesis of high-quality c-BAs remains challenging, and only a few research groups have mastered its production process. Therefore, considering both the material’s significance and national strategic needs, the controllable synthesis of large-sized, high-quality c-BAs has become exceptionally important. Herein, we report the reproducible synthesis of high-quality, millimeter-sized c-BAs crystals via chemical vapor transport. By optimizing key parameters, including the reactant ratio, reaction temperature, and growth duration, we obtained c-BAs crystals larger than 1 mm, with a yield approaching 100% and a c-BAs product yield greater than 15%. The breakthrough of this study has laid a solid foundation for us to take the initiative in new semiconductor materials, carry out original innovative research and application exploration.

**Keywords:** cubic boron arsenide, chemical vapor transport, growth conditions, reliable preparation

As large-scale integration technology and system complexity continue to increase, the resulting rise in power density has turned heat dissipation from a packaging-process issue into a materials issue[1]. For high-power devices based on wide-bandgap (e.g., GaN and SiC) and ultra-wide-bandgap (e.g., $\beta$-$Ga_2O_3$) semiconductors, heat loads and thermal resistance pose serious challenges[2,3]. Device reliability degrades exponentially with temperature, and overheating is one of the primary causes of electronic component failure[2,4]. In the field of new energy vehicles, effective thermal management can improve charge–discharge efficiency by about 30% and extend cycle life by 20–40%[5]. At present, efficient thermal management is largely expected to be achieved through new materials with excellent thermal conductivity[6,7]. However, each existing high-thermal-conductivity material has its limitations: single-crystal diamond has a very high thermal conductivity ($\approx 2200\ W \cdot m^{-1} \cdot K^{-1}$), but its large-area integration is costly and suffers from poor compatibility[8,9]. Graphene (Gr) also exhibits high in-plane thermal conductivity, and carbon nanotubes (CNTs) exhibit high axial thermal conductivity, but their pronounced anisotropy limits their applications[10,11]. Metals such as Cu have good thermal conductivity, but because they are electrically conductive, they cannot be in direct contact with devices[12]. It is therefore particularly important to develop materials that simultaneously possess ultrahigh thermal conductivity and good semiconducting transport properties. It is against this backdrop that cubic boron arsenide (c-BAs, zinc-blende structure) has attracted attention. In 2013, using first-principles calculations of phonon transport properties and solving the phonon Boltzmann transport equation, Lindsay et al. predicted a room-temperature thermal conductivity above 2000 $W \cdot m^{-1} \cdot K^{-1}$ for c-BAs, comparable to that of diamond. The combination of a B-to-As atomic mass ratio close to 7 and distinctive bonding characteristics gives zinc-blende c-BAs a large acoustic–optical phonon frequency gap and acoustic-branch bunching. These features significantly compress the three-phonon scattering phase space, especially suppressing acoustic–acoustic–acoustic and acoustic–acoustic–optical scattering processes, thereby extending phonon lifetimes and enhancing lattice thermal conductivity[13]. In 2016, Ma et al. experimentally verified the large acoustic–optical phonon band gap and acoustic-branch bunching in c-BAs by inelastic X-ray scattering. However, considering only three-phonon scattering may overestimate the intrinsic thermal conductivity of c-BAs[14]. First-principles calculations by Feng et al. showed that, because the three-phonon scattering phase space is significantly restricted, four-phonon scattering becomes a non-negligible phonon relaxation channel, reducing the theoretical room-temperature thermal conductivity obtained with only three-phonon scattering from about 2200 to about 1400 $W \cdot m^{-1} \cdot K^{-1}$ [15].

As-grown c-BAs crystals may contain point defects such as substitutional impurities; these defects scatter phonons through mechanisms including mass perturbation, local changes in bond force constants, and lattice distortion[16]. In 2022, Zhou et al. studied c-BAs crystals prepared under different growth conditions and further found that additional phonon scattering caused by point defects and extended defects can lead to pronounced differences in the thermal conductivity of the crystals [17]. In addition, isotopes of different masses in natural boron introduce local mass fluctuations that break the translational symmetry of the mass distribution in the ideal lattice, giving rise to isotope scattering. In 2025, Kim et al. further increased the room-temperature thermal conductivity of c-BAs crystals through isotope enrichment, with the measured thermal conductivity of c-$^{11}BAs$ reaching 1500 $W·m^{-1}·K^{-1}$[18]. Their theoretical analysis indicates that, when only three-phonon scattering is considered, isotope purification produces a thermal conductivity enhancement of about 40%; when four-phonon scattering is additionally taken into account, this enhancement drops to about 16%, indicating that higher-order anharmonic scattering weakens the relative contribution of isotope scattering to the total thermal resistance[18]. Bao et al. used nanosecond transducer-less time-domain thermoreflectance to measure a room-temperature thermal conductivity of cubic boron arsenide above 2000 $W·m^{-1}·K^{-1}$[19], the highest value reported for c-BAs to date.

In addition to its ultrahigh thermal conductivity, c-BAs has another important feature: it is theoretically predicted to exhibit high electron and hole mobilities simultaneously. First-principles calculations by Liu et al. yielded room-temperature electron and hole mobilities for c-BAs of approximately 1400 and 2100 $cm^2·V^{-1}·s^{-1}$, respectively; the theoretical hole mobility is substantially higher than the typical hole mobilities of common semiconductors such as Si, GaAs, and GaN[20]. In 2022, Yue et al. used ultrafast pump–probe transient reflection microscopy to monitor the spatial diffusion of photoexcited carriers and measured a bipolar mobility of 1550 ± 120 $cm^2·V^{-1}·s^{-1}$ under near-bandgap pumping at 600 nm; this value is close to the bipolar transport result corresponding to the theoretically predicted electron and hole mobilities [21]. This combination of high electron and hole mobilities is beneficial for increasing logic operation speed, reducing device power consumption, and improving electrical stability under high-frequency and high-power conditions[22]. With its Vickers hardness of 22 GPa, Young's modulus of 388 GPa, and relatively low coefficient of thermal expansion ($4.1 × 10^{-6}$ $K^{-1}$)[23], c-BAs has clear application prospects for heat dissipation in high-power-density devices[24]. Heterogeneous integration of c-BAs with GaN increases the thermal boundary conductance by a factor of eight compared with a typical diamond–GaN interface and significantly reduces the device hotspot temperature[25]. The interfacial thermal conductance between c-BAs and $β$-$Ga_2O_3$, calculated using a machine-learning potential, can reach approximately 750 $MW·m^{-2}·K^{-1}$, underscoring the potential of c-BAs as an ideal material for the thermal management of electronic devices[26] Therefore, c-BAs is not only an important candidate for overcoming the performance bottlenecks of silicon-based materials but is also expected to drive technological advances in multiple fields, including high-performance computing, power electronics, and advanced thermal management.

The synthesis of boron arsenide can be traced back to the 1960s. However, constrained by the high melting point of boron (about 2076 °C), the high vapor pressure of arsenic, and the ready formation of amorphous phases and metastable $B_{12}As_2$ at high temperatures, subsequent research stagnated for a long time[27]. A breakthrough in the synthesis of high-thermal-conductivity boron arsenide was not achieved until 2018[28~30]. Three independent teams from the United States—the University of Houston[30], the University of California [28], and the University of Texas at Dallas[29]—almost simultaneously improved the chemical vapor transport (CVT) method and prepared single-crystal c-BAs, with room-temperature thermal conductivity reaching 1000 $W·m^{-1}·K^{-1}$ [21]. In the same year, Xing et al. used $TeI_4$-mediated transport with an internal pressure of up to 8 atm to increase the crystal size to about 2 mm[31]. Gamage et al. used nucleation sites such as c-BAs seed crystals and quartz rods to grow larger boron arsenide crystals (currently with a maximum size of 7 mm) [32]. In recent years, to overcome the bottlenecks of slow CVT growth, transport-agent contamination, and limited size scalability, Koirala et al. developed a liquid-arsenic flux method in 2023 and obtained millimeter-sized, highly uniform single crystals[33]. The main obstacle facing boron arsenide is the difficulty of crystal growth, which imposes stringent requirements on parameters such as the purity of the raw materials, the cleanliness of the experimental vessels, the raw-material ratio, the selection of the transport agent, and the reaction temperature[34]. In this work, by continuously exploring the CVT growth conditions for cubic boron arsenide, we successfully prepared single-crystal cubic boron arsenide. The specific details of the optimal experimental conditions are as follows.

Before the reaction, the quartz tube is soaked in 0.5% hydrofluoric acid solution for 8 h to remove surface contaminants, then ultrasonically cleaned several times with distilled water and anhydrous ethanol. After drying in an oven, the quartz tube is placed in a CVT furnace, heated to 1000 °C, and held for 10 h to thoroughly remove residual organic contaminants. The cleaned quartz tube and starting materials are then stored together in a glovebox (water and oxygen contents below 0.01 ppm) for more than one week. It should be emphasized that the purpose of thoroughly cleaning the quartz tube is to remove contaminants such as water, hydroxyl groups, and organic residues adsorbed on the tube wall; under high-temperature, vacuum, and halogen-transport conditions, these contaminants can release O-, H-, or C-containing species, and trace metal impurities can also be released from the tube. These species may participate in the c-BAs reaction and even introduce uncontrolled nucleation centers, causing polycrystalline nucleation and degrading crystal quality[31,35~36]. The specific synthesis steps for c-BAs are shown in Figure 1(a). High-purity boron granules (B, 99.9999%, purchased from Sigma), arsenic granules (As, 99.99999%, purchased from Sigma), and ammonium iodide granules ($NH_4I$, 99.999%, purchased from Sigma) are mixed and ground together and then loaded into a quartz tube. The B:As molar ratio is 1:2.3, and the amounts of B, As, and $NH_4I$ loaded are 0.0188 g, 0.3 g, and 0.1508 g, respectively. The quartz tube is 13 cm long, with an inner diameter of 8 mm and an outer diameter of 10 mm. It is then evacuated to high vacuum (better than $10^{-5}$ mbar) and sealed; the iodine vapor density in the sealed tube is approximately 20 $mg/cm^3$. The reaction is carried out in a three-zone horizontal tube furnace, with the zone temperatures set to 900 °C, 800 °C, and 800 °C, respectively. The heating and cooling rates are controlled at 0.5 °C/min, and the actual temperatures in the three zones during the holding stage are 900 °C, 825 °C, and 800 °C, respectively. During the reaction, $NH_4I$ in the source zone undergoes the following dissociation and gas-phase equilibrium processes upon heating and participates in the transport of B:

$NH_4I(s) \rightleftharpoons NH_3(g) + HI(g)$; $2HI(g) \rightleftharpoons H_2(g) + I_2(g)$; $2B(s) + 3I_2(g) \rightleftharpoons 2BI_3(g)$;

$2B(s) + 3H_2(g) \rightleftharpoons B_2H_6(g)$; $4As(s) \rightarrow As_4(g)$

In the growth zone:

$4BI_3(g) + As_4(g) \rightleftharpoons 4BAs(s) + 6I_2(g)$; $2B_2H_6(g) + As_4(g) \rightleftharpoons 4BAs(s) + 6H_2(g)$

Among these species, $BI_3$ is an important boron-containing vapor species in the iodine-assisted chemical vapor transport of BAs and can convert solid-phase B into boron iodides that are readily transported in the gas phase. Under the temperature gradient, $BI_3$ and gas-phase species such as $As_4$ migrate from the source zone to the growth zone, where they deposit BAs while simultaneously releasing iodine vapor, thereby achieving recycling of the transport agent[29,37].

After 5 weeks of reaction, we obtained highly crystalline c-BAs in the growth zone. c-BAs crystallizes in the zinc-blende structure, with a face-centered cubic (fcc) lattice in which the B and As sublattices interpenetrate and the atoms are covalently bonded in a tetrahedral geometry (Figure 1(b)). The morphology of the synthesized material was characterized using a Thermo Scientific Apreo 2S scanning electron microscope (SEM) and a Thermo Scientific Tecnai G2 F20 S-TWIN field-emission transmission electron microscope (TEM). As shown in the SEM image in Figure 1(c), the obtained crystals are larger than 1 mm in size. The elemental maps of the sample are shown in Figure 1(d); both major elements, B and As, were detected and found to be uniformly distributed. Figure 1(e-f) presents a TEM image of c-BAs and the corresponding selected-area diffraction (SAD) pattern. Clearly, the SAD pattern shows sharp, regularly spaced diffraction spots arranged approximately hexagonally. After calibration, this pattern matches the diffraction features of c-BAs along the $<110>$ zone axis, indicating a highly crystalline zinc-blende structure. In the high-resolution TEM (HRTEM) image (Figure 1(g)), the lattice spacing of 0.277 nm is assigned to the (111) plane of c-BAs[28].

In addition, various spectroscopic techniques were used to characterize the sample, as shown in Figure 2. First, we characterized the sample using a Rigaku SmartLab high-resolution diffractometer. Its X-ray diffraction (XRD) pattern is shown in Figure 2(a); the characteristic $2\theta$ peaks at 32.3°, 37.5°, 54.1°, 64.5°, 67.8°, 80.2°, and 89.2° correspond to the (111), (200), (220), (311), (222), (400), and (331) planes, respectively [38]. All diffraction peaks in the XRD pattern can be assigned to cubic zinc-blende boron arsenide (cubic lattice constant: 4.78 Å), and no other impurity peaks were observed. The full width at half maximum (FWHM) of the main (111) peak is about 0.12°, indicating good crystalline order in the sample. The clear lattice fringes in the HRTEM image further support the existence of an ordered c-BAs lattice in the selected region. The Raman and photoluminescence (PL) spectra of c-BAs were acquired at room temperature using a Horiba iHR320 spectrometer equipped with a 532 nm excitation laser. From the Raman spectrum (Figure 2(b)), we observed two Raman peaks at 700 and 720 $cm^{-1}$. The peak at 700 $cm^{-1}$ corresponds to the longitudinal optical (LO) phonon mode of $^{11}B$, while the peak at 720 $cm^{-1}$ is associated with scattering caused by the high phonon density of states of the $^{10}B$ isotope[28]. The weak, broad Raman peak near 1401 $cm^{-1}$ is assigned to intrinsic second-order Raman scattering of c-BAs, consistent with literature reports[39]. At room temperature, the PL spectrum (Figure 2(c)) showed a main emission feature at 1.728 eV. Although c-BAs has an indirect band gap of 1.835 eV and a direct band gap of 4.24 eV[40], band-edge-related PL is also observed[34,41]. Furthermore, we performed X-ray photoelectron spectroscopy (XPS) on the sample using a PHI 5000 Versa Probe III spectrometer to characterize the surface chemical composition and bonding states of c-BAs. In the survey XPS spectrum (Figure 2(d)), the characteristic peaks of B and As are observed, including B 1s, As 3p, As 3d, and the B KLL Auger peak, indicating the presence of BAs-related elemental signals on the sample surface. Weak O 1s and C 1s peaks were also observed and are attributed to unavoidable surface contamination (adsorbed hydrocarbons and oxygen-containing species) after exposure to air. The high-resolution B 1s spectrum (Figure 2(e)) shows a single component with a main peak at about 188 eV; after peak fitting, this peak is assigned to B–As bonds[42], and no obvious B–O signal is observed near 192 eV. After peak fitting, the high-resolution As 3d spectrum (Figure 2(f)) is resolved into two sets of spin–orbit doublets: the stronger peaks at about 41.2 and 42.0 eV are assigned to As $3d_{5/2}$ and As $3d_{3/2}$ of B–As bonds, respectively; the weaker peaks at about 43.5 and 44.4 eV are assigned to As $3d_{5/2}$ and As $3d_{3/2}$ of As–O bonds, respectively. The peak positions and spin–orbit splitting are consistent with the binding energies of c-BAs and As in surface oxides, indicating that the sample surface is dominated by B–As bonding, with slight surface oxidation[43].

The effects of different CVT process parameters on cubic boron arsenide products are summarized in Tables 1 and 2. Table 1 summarizes the effects of different B/As feed ratios and source/growth-zone temperatures on c-BAs products under fixed conditions of a boron charge of 18.8 mg, an iodine transport-agent concentration of 20 $mg/cm^3$, and a holding time of 3 weeks. At source/growth-zone temperatures of 950/850 °C, when B/As = 1:0.5, no c-BAs product was obtained in the reaction tube, indicating that the arsenic supply was insufficient to support nucleation and growth of the target phase. As the arsenic content increased from B/As = 1:1.0 to 1:1.5, 1:2.0, and 1:2.3, the resulting crystal size increased from about 100 μm to about 150, 200, and 200 μm, respectively, and the c-BAs mass increased from 1.5 mg to 3.8, 4.6, and 5.1 mg, respectively. Based on the theoretical mass of c-BAs assuming complete conversion of the charged boron (149.1 mg), the c-BAs yield increased from 1.0% to 3.4%, indicating that a moderate excess of arsenic can maintain sufficient arsenic vapor pressure and promote crystal growth. However, when the arsenic content was further increased to B/As = 1:2.5, excessive pressure inside the reaction tube caused the quartz tube to burst. With B/As fixed at 1:2.3, we lowered the reaction temperature. When the source/growth-zone temperatures were reduced from 950/850 to 920/820 and 900/800 °C, the crystal size increased from about 200 μm to about 300 and 500 μm, and the c-BAs yield increased from 3.4% to 4.2% and 5.0%, indicating that lower source/growth-zone temperatures favor the growth of larger crystals from the limited transported material. When the temperature was further lowered to 880/780 °C, the size and yield of c-BAs changed only slightly, possibly because the decrease in source-zone evaporation and transport rates caused the beneficial effect of further cooling on crystal growth to saturate, so the amount of product no longer increased. Table 2 summarizes the effects of different CVT holding times and different reaction batches on c-BAs products. As the holding time increased from 2 to 3, 4, and 5 weeks, the crystal size increased from about 100 μm to about 500, 800, and 1000 μm, respectively, and the c-BAs yield increased from 2.1% to 5.0%, 9.7%, and 15.4%, respectively, showing an accelerating upward trend. This indicates that, during longer holding times, the iodine transport agent continuously transports boron and arsenic from the source zone to the growth zone, where they are continuously deposited onto existing crystal nuclei, allowing sufficient time for crystal growth. Under the 5 weeks holding condition, we performed six independent reaction batches (#1–#6). All six batches successfully yielded millimeter-scale c-BAs crystals with sizes of about 1000–1100 μm, and the product masses ranged from 23.1 to 30.1 mg. The c-BAs yields all exceeded 15%, the crystal sizes were essentially consistent across batches, and no failed batches occurred (no c-BAs crystals with sizes of 1 μm or more were collected). The success rate across reaction tubes, defined as the number of tubes yielding c-BAs crystals divided by the total number of tubes counted, was 100%, indicating that c-BAs can be formed stably and reproducibly under these process conditions.

By optimizing the key synthesis parameters of the CVT method, this work effectively overcomes the instability of the synthesis process and successfully achieves robust preparation of millimeter-scale cubic boron arsenide (c-BAs), providing a material foundation for in-depth exploration of its intrinsic physical properties and device applications. Looking ahead, the scalable preparation of large (centimeter-scale) single-crystal boron arsenide is the first step toward its industrial application and is expected to realize its application potential in multiple fields. In the semiconductor industry, it can serve both as an active semiconductor layer in device operation and as a high-efficiency heat-dissipation substrate, working synergistically with wide-bandgap materials such as GaN and SiC to enhance the performance of power electronic devices. In fields such as electric vehicles, communication base stations, data centers, high-power radio-frequency (RF) devices, and advanced packaging, c-BAs is also expected to reduce the energy consumption of cooling systems and improve energy conversion efficiency.

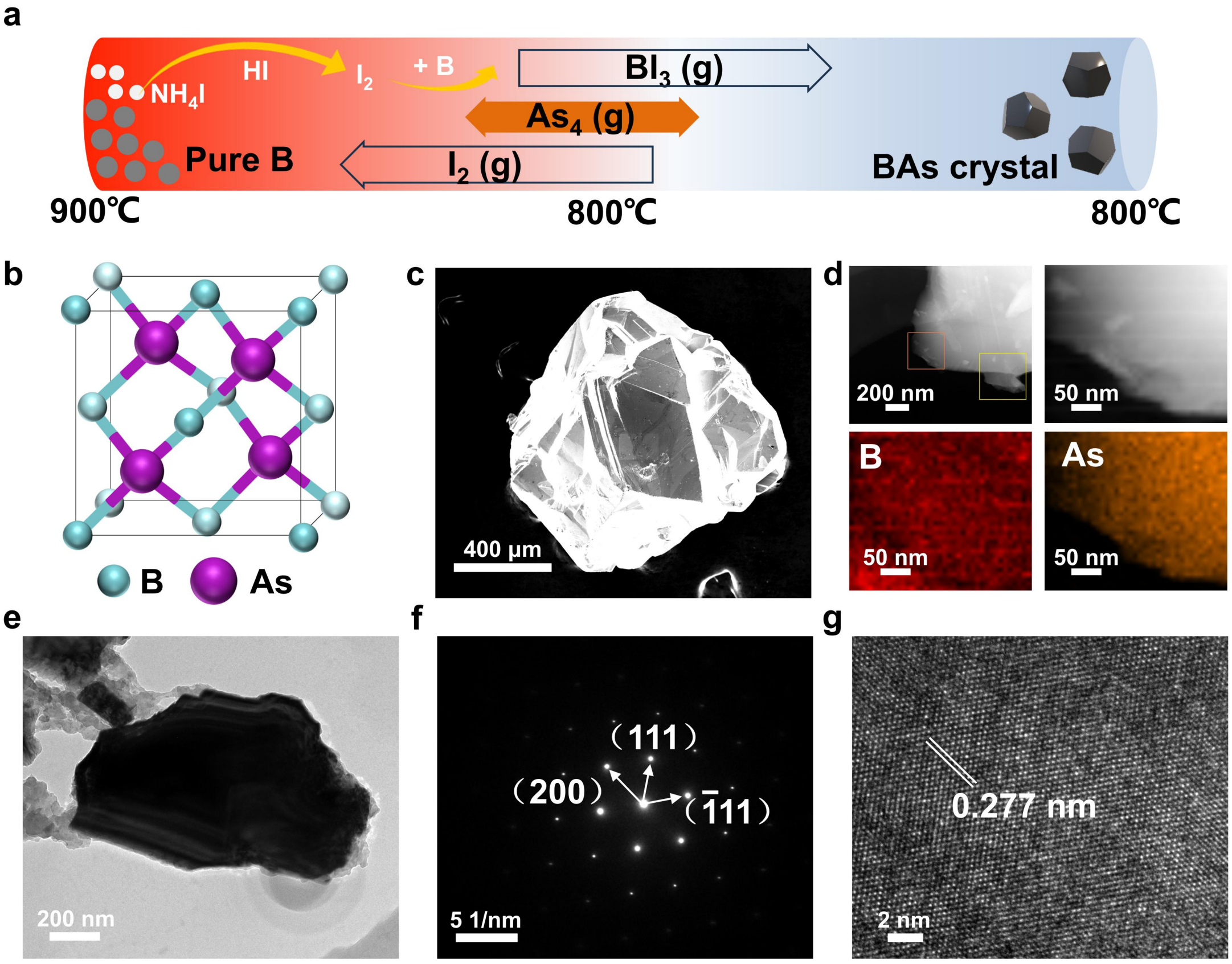

Figure 1 Fabrication and microscopic characterization of c-BAs. (a) Schematic illustration of CVT growth of c-BAs. (b) Atomic structures of c-BAs. (c) SEM image of c-BAs. TEM elemental mapping (d), TEM image (e) and related SAD patterns (f), High-resolution TEM image (g) of c-BAs.

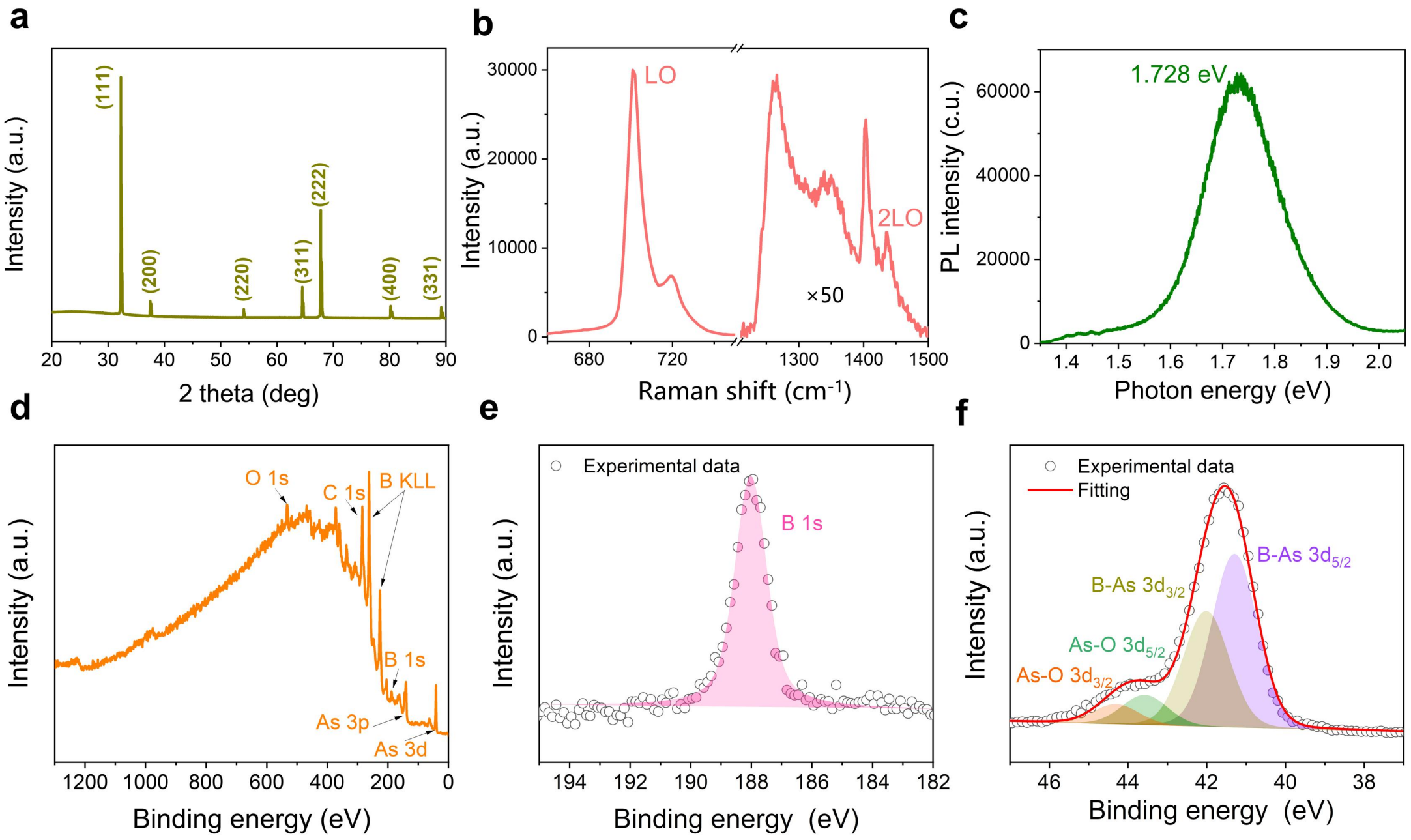

Figure 2 Spectroscopic and energy spectrum characterization of c-BAs. (a) XRD patterns. (b) Raman spectra. (c) PL spectra. (d) XPS wide-scan survey spectra. High-resolution XPS of B 1s (e) and As 3d (f) in c-BAs.

Table 1 Effects of the B/As ratio and reaction temperature on the c-BAs products

| B/As ratio | $m_B$ (mg) | $I_2$ conc. (mg/cm$^3$) | $T_{source}$ (℃) | $T_{growth}$ (℃) | $T_{soak}$ (℃) | size (μm) | $m_{c\text{-}BAs}$ (mg) | Product yield (%) |
|---|---|---|---|---|---|---|---|---|
| 1:0.5 | 18.8 | 20 | 950 | 850 | 3 weeks | None | None | None |
| 1:1.0 | 18.8 | 20 | 950 | 850 | 3 weeks | ~100 | 1.5 | 1.0 |
| 1:1.5 | 18.8 | 20 | 950 | 850 | 3 weeks | ~150 | 3.8 | 2.5 |
| 1:2.0 | 18.8 | 20 | 950 | 850 | 3 weeks | ~200 | 4.6 | 3.1 |
| 1:2.3 | 18.8 | 20 | 950 | 850 | 3 weeks | ~200 | 5.1 | 3.4 |
| 1:2.5 | 18.8 | 20 | 950 | 850 | 3 weeks | CVT exploded | | |
| 1:2.3 | 18.8 | 20 | 920 | 820 | 3 weeks | ~300 | 6.2 | 4.2 |
| 1:2.3 | 18.8 | 20 | 900 | 800 | 3 weeks | ~500 | 7.4 | 5.0 |
| 1:2.3 | 18.8 | 20 | 880 | 780 | 3 weeks | ~500 | 7.1 | 4.8 |

Table 2 Effects of the CVT holding time and growth batch on the c-BAs products

| B/As ratio | $m_B$ (mg) | $I_2$ conc. (mg/cm$^3$) | $T_{source}$ (℃) | $T_{growth}$ (℃) | $T_{soak}$ (℃) | size (μm) | $m_{c\text{-}BAs}$ (mg) | Product yield (%) |
|---|---|---|---|---|---|---|---|---|
| 1:2.3 | 18.8 | 20 | 900 | 800 | 2 weeks | ~100 | 3.2 | 2.1 |
| 1:2.3 | 18.8 | 20 | 900 | 800 | 3 weeks | ~500 | 7.4 | 5.0 |
| 1:2.3 | 18.8 | 20 | 900 | 800 | 4 weeks | ~800 | 14.5 | 9.7 |
| 1:2.3 (#1) | 18.8 | 20 | 900 | 800 | 5 weeks | ~1000 | 23.1 | 15.4 |
| 1:2.3 (#2) | 18.8 | 20 | 900 | 800 | 5 weeks | ~1000 | 25.2 | 16.9 |
| 1:2.3 (#3) | 18.8 | 20 | 900 | 800 | 5 weeks | ~1000 | 25.4 | 17.0 |
| 1:2.3 (#4) | 18.8 | 20 | 900 | 800 | 5 weeks | ~1000 | 28.2 | 18.9 |
| 1:2.3 (#5) | 18.8 | 20 | 900 | 800 | 5 weeks | ~1100 | 30.1 | 20.2 |
| 1:2.3 (#6) | 18.8 | 20 | 900 | 800 | 5 weeks | ~1000 | 26.7 | 17.9 |